\documentclass{article}

\usepackage[dblblindworkshop, final]{neurips_2026}
\workshoptitle{NewInML}

\usepackage[utf8]{inputenc} 
\usepackage[T1]{fontenc}    
\usepackage{hyperref}       
\usepackage{url}            
\usepackage{booktabs}       
\usepackage{amsfonts}       
\usepackage{nicefrac}       
\usepackage{microtype}      
\usepackage{xcolor}         

\usepackage{amsmath}
\usepackage{graphicx}
\usepackage{color}
\usepackage{amssymb}
\usepackage{algorithm}
\usepackage{algpseudocode}
\usepackage{amsthm}
\usepackage{multirow}
\usepackage{amsmath,amsfonts,bm}

\def\eqref#1{equation~\ref{#1}}

\def\1{\bm{1}}

\DeclareMathAlphabet{\mathsfit}{\encodingdefault}{\sfdefault}{m}{sl}
\SetMathAlphabet{\mathsfit}{bold}{\encodingdefault}{\sfdefault}{bx}{n}

\newtheorem{claim}{Claim}
\newtheorem{proposition}{Proposition}

\newcommand{\mscale}{\textsc{M-Scale}}
\newcommand{\mrandom}{\textsc{M-Random}}

\newcommand{\chg}[1]{#1}
\newcommand{\chgblock}{}

\usepackage{etoolbox}
\makeatletter
\renewcommand\thanks[1]{%
  \stepcounter{footnote}%
  \protected@xdef\@thanks{\@thanks
    \protect\footnotetext[\the\c@footnote]{#1}}}
\makeatother

\newcommand{\repo}{code repository\footnote{\chg{\url{https://github.com/najlasadek/ldp-melody-reidentification}}}}

\title{Equal $\bm{\varepsilon}$, Unequal Exposure: Re-identification Disparities in LDP for Music\thanks{The work started while the authors were affiliated with the department of Electrical and Computer Engineering at the American University of Beirut (AUB).}}

\author{%
  Najla Sadek \\
  Department of Computer Science\\
  University of Oxford\\
  \texttt{najla.sadek@cs.ox.ac.uk} \\
  \And
  Razane Tajeddine \\
  Department of Mathematics and Systems Analysis\\
  Aalto University\\
  \texttt{rstajeddine@gmail.com} \\
}

\begin{document}

\maketitle

\begin{abstract}
Local differential privacy (LDP) provides a formal $(\varepsilon,\delta)$-guarantee. 
Under pure LDP ($\delta=0$), mechanisms with the same $\varepsilon$ satisfy
the same worst-case indistinguishability bound, yet this does not necessarily imply the same
empirical re-identification risk in practice.
In this paper, we design two $\varepsilon$-LDP randomised-response mechanisms for melodic sequences
that operate independently on each note \chg{(per-note $\varepsilon$-LDP over pitch classes)}. With probability $p(\varepsilon)$, the note is
retained; otherwise, it is replaced by a note drawn
from a chosen set of pitch classes.
The mechanisms differ only in the replacement set: one is \emph{structure-agnostic},
which samples each replacement from a random set of seven pitch classes drawn per melody, and one is
\emph{structure-aware}, which restricts the sampling to the fixed C-major scale
$\{$C, D, E, F, G, A, B$\}$.
Using a 1-nearest-neighbour retrieval attack with a length-normalised melodic distance on 200 European folksongs from the
Essen collection, we demonstrate that the structure-aware mechanism leaks up to
\textbf{2.9}$\times$ more melodic identity than its structure-agnostic counterpart at $\varepsilon = \ln 4$ (572 vs.\ 195 correct retrievals out of 6{,}000 queries; the relationship is non-monotonic in $\varepsilon$).
A naive mechanism-agnostic evaluator would overstate this gap, observing up to a $4.8\times$ advantage.
Extending the analysis to Meertens~500 (Dutch folk music, $\chi=8.8\%$, where $\chi$
denotes the fraction of notes outside the C-major scale) and
SymbTr~200 (Turkish makam, $\chi=21.5\%$) shows the gap \chg{varies} with corpus
chromaticity, reaching up to \textbf{3.4$\times$} and \textbf{2.1$\times$} respectively, with the SymbTr gap shrinking to parity or a slight reversal at high $\varepsilon$.
On a highly chromatic jazz corpus ($\chi=37.9\%$, Weimar Jazz Database),
the effect \emph{reverses}: the structure-aware mechanism becomes
\emph{less} identifiable than the structure-agnostic one
(ratio ${<} 1$ across all $\varepsilon$ \chg{under our retrieval-based attackers),
although a likelihood-based attacker restores a modest ratio ${>}1$, so the
direction of the effect depends on the attacker as well as the corpus}.
These findings establish that equal $\varepsilon$ does not ensure equal privacy exposure. Re-identification risk depends not only on the privacy budget but also on the structural relationship between the corpus and the chosen replacement set,
a factor that practitioners must audit independently of $\varepsilon$.
\end{abstract}

\section{Introduction}\label{sec:introduction}

Differential privacy (DP) \cite{dwork2006calibrating} bounds how much any individual's data can influence an algorithm’s output. 
Local differential privacy (LDP) \cite{erlingsson2014rappor} is a stricter variant in which each user perturbs their data before sharing it with the central server, removing the need to trust the data collector. 
The parameter $\varepsilon$ defines the privacy budget, where smaller $\varepsilon$ implies stronger privacy.
Prior work extends LDP to sequential data: trajectories \cite{zhang2023trajectory},
symbolic sequences \cite{chen2023differential}, Markov models \cite{guner2023learning}.
These mechanisms are evaluated through reconstruction error or aggregate model fidelity.

Symbolic music provides a natural setting where such mechanisms are needed.
A platform that releases perturbed listening or query logs must still keep its
full catalogue private from an analyst who already holds that catalogue as a
candidate set: in our paper, the risk is that the analyst re-links a perturbed log entry back to
the specific track a user played, not that the melody is unknown to them.
\chg{Such re-linking exposes an individual's listening or practice history, which can
reveal religious, cultural or political affiliation (e.g.\ hymns, protest songs or
diaspora repertoire).}
In each case, the melody is the sensitive item and a perturbation mechanism is a
natural protection. Melodies are sequences of discrete pitch events, and the music information retrieval (MIR)
community has developed rich similarity metrics that an adversary could exploit.
We study the \emph{re-identification risk}: whether the original melody can be recovered
from its perturbed version by searching a known database of candidates. \\

\textit{Full proofs, the likelihood-based attacker, and Monte Carlo verification are in the appendix; code and data for reproducibility are available at the \repo.}

\subsection{The structure-awareness trap}

To privatise a melody under LDP, one must choose a replacement alphabet
$\mathcal{A}$, the set of pitch classes used for substitution.
A natural design choice is to restrict $\mathcal{A}$ to musically meaningful
values, such as the seven notes of a diatonic scale, so that perturbed outputs
remain harmonically plausible.
We compare two mechanisms: the \mscale\ mechanism, which fixes the replacement set $\mathcal{A}$ to the seven pitch classes of the C-major scale ($\mathcal{A} = \{C, D, E, F, G, A, B\}$), and the \mrandom\ mechanism, which draws a fresh random 7-note replacement set $\mathcal{A}$ per melody.
Both mechanisms apply randomised response, a perturbation scheme where each input symbol is retained with probability $p$ or replaced uniformly from the remaining alphabet elements. Both satisfy the same $\varepsilon$-LDP guarantee, because $p$ depends only on the alphabet size $k=7$ \cite{chen2023differential,zhang2023trajectory}.
Both mechanisms are formally defined in Section~\ref{sec:method}.

\noindent
Denote a melody as $m$ and its perturbed output as $m'$. The \emph{chromatic
fraction} $\chi(m)$ is the proportion of notes in $m$ that is outside the C-major scale.
LDP requires that notes outside $\mathcal{A}$ are never retained, and are always replaced
uniformly from $\mathcal{A}$. This is required to ensure indistinguishability across inputs.
For the \mscale\ mechanism, this forces $\chi(m') = 0$ for every output regardless of the input.
For the \mrandom\ mechanism, whose random $\mathcal{A}$ almost always includes chromatic pitch classes (all but one of the $\binom{12}{7}=792$ possible sets do),
$\mathbb{E}[\chi(m')] > 0$.
The two mechanisms therefore induce distinct output chromatic statistics. This difference
is a structural fingerprint that a mechanism-aware attacker can exploit, despite identical
$\varepsilon$. This effect is not captured by the $\varepsilon$-LDP guarantee. 

Prior work on structure-aware LDP \cite{mao2024privshape,wang2022local} shows that
preserving data structure (valid shapes, frequent patterns) improves utility under identical $\varepsilon$, but
does not ask whether the improved fidelity increases re-identification risk.
We now situate this observation within prior work.

Throughout, both mechanisms are applied as a perturbation layer on top of
pre-existing, real-world monophonic melodies drawn from four public symbolic-music
corpora (Section~\ref{sec:method}); no melodies are hand-authored or synthetically
generated, except for a dedicated balanced-key control used only to isolate
key-distribution skew from mechanism structure.

\subsection{Contributions}

Our main contributions are as follows:

\begin{enumerate}
  \item \textbf{Retrieval-based re-identification analysis.} We introduce
        the 1-nearest-neighbour retrieval as a measure of re-identification risk under LDP, using similarity metrics from MIR~\cite{mongeau1990comparison,ahonen2011compression}, normalised by melody length.

  \item \textbf{Three attacker levels.} We introduce three attacker levels. The \emph{mechanism-agnostic attacker} knows neither the mechanism nor $\varepsilon$, and applies the same distance to candidates from both mechanisms.
        The \emph{mechanism-aware heuristic attacker} knows the mechanism but not $\varepsilon$, and exploits the structural fingerprint with a fixed formula
        derived at $\varepsilon{=}\ln 7$.
        The \emph{mechanism-aware adaptive attacker} knows both the mechanism and
        $\varepsilon$ used, recomputing the chromatic expectation at each privacy budget.

  \item \textbf{Analytical derivation.} We derive closed-form expressions for the
        expected output chromatic fraction of both mechanisms
        (Section~\ref{sec:fingerprint}, proof in the appendix).

  \item \textbf{Empirical results across four corpora.} The re-identification ratio
        between \mscale\ and \mrandom\ varies substantially with corpus chromaticity.
        On near-diatonic corpora, \mscale\ is considerably more identifiable than
        \mrandom\ under the mechanism-aware heuristic attacker, with ratios up to $3.4\times$.
        On a highly chromatic jazz corpus, the direction reverses, exposing structure-awareness as a coupling whose sign depends on the corpus-alphabet relationship. The mechanism-agnostic attacker overstates the gap in all cases, and the mechanism-aware adaptive attacker changes it only slightly.
        Detailed results are in Section~\ref{sec:experiments}.
\end{enumerate}
\section{Related Work}
\label{sec:related}

Our work sits at the intersection of LDP for sequential data, structure-aware
perturbation mechanisms, music privacy, and melodic similarity metrics.

\noindent\textbf{LDP for sequential data.}
LDP was developed for scalar and categorical data \cite{erlingsson2014rappor}.
Extensions to sequential data include symbolic sequences \cite{chen2023differential},
geographic trajectories \cite{zhang2023trajectory}, Markov chains \cite{guner2023learning},
and correlated time series \cite{luo2025time,joseph2018local}.
These works evaluate utility through reconstruction error or aggregate model fidelity,
not instance-level re-identification.

\noindent\textbf{Structure-aware LDP.}
~\cite{mao2024privshape} and ~\citep{wang2022local} show that
restricting perturbation to valid shapes or frequent patterns improves utility under
identical $\varepsilon$. Neither investigates whether the improved fidelity facilitates
re-identification. This gap is what our work addresses.

\noindent\textbf{Music privacy.}
~\cite{liu2026ts} demonstrate that membership inference against generative
music models achieves 14.6\% TPR at 1\% FPR via structural tokens. Their method is
a post-hoc auditing tool; our LDP framework provides formal privacy guarantees at
publication time.

\noindent\textbf{Melodic similarity as attack surface.}
MIR research provides the adversary's toolkit: weighted edit distance \cite{mongeau1990comparison},
geometric chain distance \cite{aloupis2006algorithms}, compression similarity
\cite{ahonen2011compression}, and contour matching \cite{dowling1971contour}.
We apply interval-sequence Hamming distance for its transposition-invariance, augmented
with a chromatic-fraction term that exploits the structural fingerprint.

\section{Method}
\label{sec:method}

We now formalise the two mechanisms, the distance metric, the attack protocol,
and the corpora used throughout the paper.

\subsection{Preliminaries}

Melodies are represented as sequences of MIDI pitches $m_i$, whose pitch class is $m_i \bmod 12$. The octave component is kept unchanged, as the perturbation mechanism operates only on pitch classes. \chg{The octave and the melody length are therefore released unperturbed and lie outside the $\varepsilon$-LDP guarantee (Appendix~\ref{app:ldpproof}); since both are identical under the two mechanisms, they affect absolute risk but not the \mscale/\mrandom\ comparison.}
$\chi(m)$ denotes the chromatic fraction of melody $m$. $\chi(m')$ and $\chi(c)$ denote the same for a perturbed output and a candidate; $f=\chi(m)$ in equations.
$p = e^\varepsilon/(e^\varepsilon+6)$ is the per-note retention probability; $\alpha\approx 1.66$ is a variance-matching weight (derivation in the appendix).

\subsection{Mechanisms}

We define two mechanisms, \mscale\ and \mrandom, each applying note-level
randomised response over a replacement alphabet $\mathcal{A}$ of $k=7$ pitch classes.
Each note is retained with probability $p = e^\varepsilon/(e^\varepsilon+6)$ if its
pitch class is in $\mathcal{A}$, and replaced uniformly from the remaining 6 elements
of $\mathcal{A}$ otherwise. Notes outside $\mathcal{A}$ are always replaced uniformly
from $\mathcal{A}$, and are never retained (this is required for $\varepsilon$-LDP). Because the
randomised-response probability depends only on $k$, both mechanisms satisfy the same
$\varepsilon$-LDP guarantee \cite{chen2023differential,guner2023learning} (proof and pseudocode in the appendix).
\chg{The guarantee is per note and over pitch classes: by basic composition, a melody
of $n$ notes satisfies $n\varepsilon$-LDP, so the $\varepsilon$ values we test are
per-note budgets, not realistic melody-level ones. Both mechanisms compose
identically, so the comparison between them is unaffected.}

\noindent
\textbf{\mrandom\ (structure-agnostic):} $\mathcal{A}$ (7 pitch classes) is sampled uniformly at random from $\{0,\ldots,11\}$ per melody, drawn independently but fixed during
perturbation. The $\varepsilon$-LDP guarantee holds for every realisation of
$\mathcal{A}$, and thus unconditionally.

\noindent
\textbf{\mscale\ (structure-aware):} $\mathcal{A}$  is chosen to be $\mathcal{S} =
\{0,2,4,5,7,9,11\}$ for all melodies. Diatonic notes ($\in\mathcal{S}$) are
retained with probability $p$ or replaced uniformly from the remaining 6 elements
of $\mathcal{S}$; chromatic notes ($\notin\mathcal{S}$) are always replaced
uniformly from $\mathcal{S}$.

\subsubsection{Key-signature fingerprint.}
\label{sec:fingerprint}
\begin{figure}[t]
  \centering
  \includegraphics[width=0.6\linewidth]{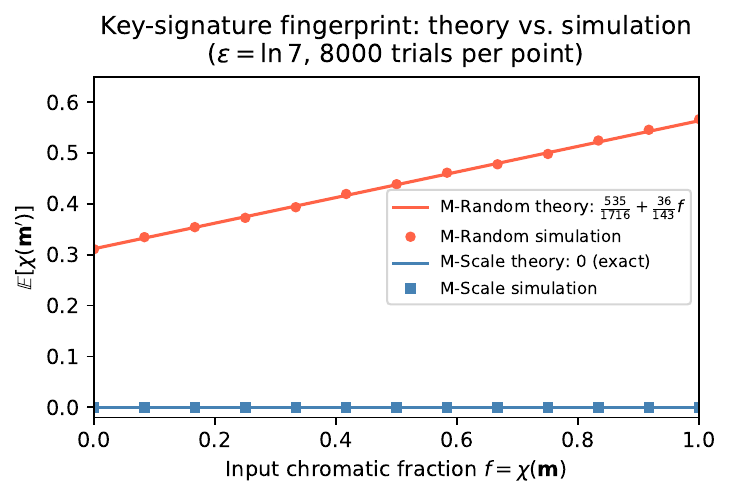}
  \caption{Key-signature fingerprint: $\mathbb{E}[\chi(m')]$ vs.\ $f = \chi(m)$
           at $\varepsilon = \ln 7$. \mscale: $\chi(m')=0$ (exact).
           \mrandom: $535/1716 + (36/143)f$ (theory vs.\ Monte Carlo, 8\,000 trials).}
  \label{fig:fingerprint}
\end{figure}

The two mechanisms produce statistically distinguishable output chromatic fractions
(Figure~\ref{fig:fingerprint}). For \mscale: $\chi(m') = 0$ for all outputs.
For \mrandom:

\begin{proposition}\label{prop:mrand_chi}
At $\varepsilon = \ln 7$ ($p = 7/13$), letting $f = \chi(m)$:
\begin{align*}
\mathbb{E}[\chi(m'_{\mrandom})] &= P_{dc} + (P_{cc} - P_{dc})\,f \\
&= \frac{535}{1716} + \frac{36}{143}\,f \approx 0.3118 + 0.2517\,f,
\end{align*}
where $P_{cc} = 967/1716$ is the probability a chromatic input note produces a chromatic output, and $P_{dc} = 535/1716$ is the same probability for a diatonic input note.
\end{proposition}

\noindent\textit{Proof sketch.}
Conditioning on whether the input pitch class lies in $\mathcal{A}$ gives $P_{cc}$ and $P_{dc}$; see the appendix for the derivation.

\noindent More generally, for any $\varepsilon$ with $p = e^\varepsilon/(e^\varepsilon+6)$:
\begin{align*}
P_{cc}(p) &= \frac{7}{12}\!\left[p + (1-p)\cdot\frac{4}{11}\right] + \frac{5}{12}\cdot\frac{4}{11}, \\
P_{dc}(p) &= \frac{7}{12}\cdot(1-p)\cdot\frac{5}{11} + \frac{5}{12}\cdot\frac{5}{11}, \\
\mathbb{E}[\chi(m'_{\mrandom})] &= P_{dc}(p) + \bigl(P_{cc}(p) - P_{dc}(p)\bigr)\,f.
\end{align*}
Proposition~\ref{prop:mrand_chi} is the special case at $p=7/13$.
The mechanism-aware adaptive attacker recomputes this expression at the correct
$p$ for each $\varepsilon$. \\

\noindent
This divergence is the structural fingerprint: since candidates with $\chi(c)$
closer to $\chi(m')$ are ranked higher by $d(\cdot,\cdot)$, the deterministic
gap $\chi(m')=0$ for \mscale\ directly narrows the candidate pool. The case $\varepsilon=\ln 7$ is validated against Monte Carlo simulation in Figure~\ref{fig:fingerprint}.

\subsection{Distance Metric}

A melody is characterised by its sequence of consecutive intervals rather than absolute pitches. Two melodies that share the same interval sequence are therefore identical up to transposition. The \emph{interval-Hamming distance} counts mismatched consecutive intervals and is therefore transposition-invariant. Intervals are computed on MIDI pitches, so they include octave changes, which both mechanisms release unperturbed:

\[
d_{\mathrm{IH}}(a,b) = \sum_{i=1}^{\min(|a|,|b|)-1}
  \mathbf{1}\bigl[(a_{i+1}-a_i)\neq(b_{i+1}-b_i)\bigr].
\]
We add a \emph{chromatic-fraction term} to exploit the fingerprint. Candidates whose $\chi(c)$ differs from $\chi(m')$ receive a higher distance score and are therefore ranked lower in the retrieval list. Because $d_{\mathrm{IH}}$ counts mismatches over the
shorter melody, we normalise by its $n-1$ intervals so that short candidates are not
favoured (Appendix~\ref{app:lengthnorm}):
\[
  d(a,b) = \frac{d_{\mathrm{IH}}(a,b)}{n-1} + \alpha\,|\chi(a)-\chi(b)|,
\]
where $n=\min(|a|,|b|)$ and $\alpha\approx 1.66$ is chosen by variance matching
so both terms contribute equal marginal variance (refer to the appendix).

\subsection{Attack Protocol}
\label{sec:attack}

We evaluate re-identification risk as 1-nearest-neighbour retrieval in a closed-world setting, where the attacker holds the full database of original melodies. $\mathrm{Acc}@1$ is the fraction of queries for which the correct original is ranked first. To compare mechanisms, we define the \textbf{re-identification ratio} $\mathrm{Acc}@1(\mscale)/\mathrm{Acc}@1(\mrandom)$ under the same attacker and $\varepsilon$: values above~1 mean \mscale\ is more identifiable than \mrandom\ at that privacy level (pseudocode in the appendix).

\noindent
\textbf{Agnostic attacker:} does not know which mechanism produced $m'$; ranks
candidates by $d(m',\cdot)$ identically for both mechanisms.

\noindent
\textbf{Mechanism-aware heuristic attacker:} knows the mechanism but not $\varepsilon$;
applies a mechanism-specific distance exploiting the fingerprint
(Section~\ref{sec:fingerprint}).


Both mechanism-specific distances use
$d_{\mathrm{IH}}(m',c)/(n-1)+\alpha|\chi(m')-\widehat{\chi(m')}(c)|$,
where $\widehat{\chi(m')}(c)$ is the expected output chromaticity if $c$ were
the original. For \mscale, $\widehat{\chi(m')}(c)=\chi(c)$ and $\chi(m')=0$,
so the chromaticity term reduces to a penalty on $\chi(c)$:

\[
  d_{\mscale}(m',c) = \frac{d_{\mathrm{IH}}(m',c)}{n-1} + \alpha\,\chi(c).
\]
For \mrandom: the attacker uses $\hat{\chi}(c) = \tfrac{535}{1716}+
\tfrac{36}{143}\chi(c)$ (Proposition~\ref{prop:mrand_chi}) as a fixed heuristic
derived at $\varepsilon=\ln 7$, applied uniformly across all $\varepsilon$:
\[
  d_{\mrandom}(m',c) = \frac{d_{\mathrm{IH}}(m',c)}{n-1} + \alpha\,|\chi(m')-\hat{\chi}(c)|.
\]

\noindent
\textbf{Mechanism-aware adaptive attacker:} knows both the mechanism and the exact
$\varepsilon$; recomputes $\mathbb{E}[\chi(m')]$ at each privacy budget using the
closed-form expression from Proposition~\ref{prop:mrand_chi}.
\chg{It does not, however, uniformly dominate the heuristic: on Europa~200 it attains
higher \mrandom\ Acc@1 than the heuristic at $\ln 3$ and $\ln 5$, and lower at $\ln 12$ and $\ln 16$ (Table~\ref{tab:main}).}

\subsection{Dataset}

Since the fingerprint strength depends on corpus chromaticity, we evaluate on four
corpora spanning a wide range of $\chi_{\mathrm{mean}}$: Europa~200
($\chi_{\mathrm{mean}}=12.4\%$) \cite{schaffrath1995essen}, Meertens~500
($8.8\%$), SymbTr~200 ($21.5\%$), and Weimar Jazz~200 ($37.9\%$). Weimar Jazz is the most
chromatic and is included to test whether the effect reverses at high chromaticity.
All are monophonic melodies in their natural keys. \chg{Europa and Meertens are
filtered to 10--30 notes, while SymbTr and Weimar Jazz are truncated to their
first 30 notes.}
Table~\ref{tab:datasets} summarises all four datasets.

\begin{table}[h]
\centering\footnotesize
\caption{Corpus statistics. ND: near-diatonic ($\chi(m)<0.05$).
         Chr: chromatic ($\chi(m)\geq 0.05$).}
\label{tab:datasets}
\begin{tabular}{lrrrr}
\toprule
Corpus & $N$ & $\chi_{\mathrm{mean}}$ & ND & Chr \\
\midrule
Europa (Essen)    & 200 & 12.4\% & 73  & 127 \\
Meertens          & 500 & 8.8\%  & 273 & 227 \\
SymbTr (Turkish)  & 200 & 21.5\% & 34  & 166 \\
Weimar Jazz       & 200 & 37.9\% & 8   & 192 \\
\bottomrule
\end{tabular}
\end{table}

\section{Experiments}
\label{sec:experiments}

Having defined the mechanisms, distance metric, and attack protocol, we now
evaluate the re-identification risk empirically.
We apply \mscale\ and \mrandom\ to each corpus across $\varepsilon \in \{\ln 3, \ldots, \ln 16\}$
with 30 independent trials per $(\varepsilon, \text{mechanism})$ pair.
Results are reported up to $\varepsilon = \ln 16$ to remain within a practically
relevant privacy range.

\subsection{Mechanism-Agnostic Attacker \textit{(Figure~\ref{fig:ext_results}, orange line)}}

The agnostic attacker ranks candidates by $d(m', \cdot)$ identically for both
mechanisms. On Europa~200, \mscale\ leads at every $\varepsilon$, with ratios from $2.94\times$ at $\ln 3$ to $2.97\times$ at $\ln 16$, peaking at $4.78\times$ at $\ln 6$.
The same pattern holds on Meertens~500 and SymbTr~200
(Figure~\ref{fig:ext_results}), reaching $6.55\times$ at $\ln 6$ and $3.04\times$ at $\ln 5$ respectively.

\subsection{Mechanism-Aware Heuristic Attacker \textit{(Figure~\ref{fig:ext_results}, purple and pink lines)}}
\label{sec:aware-heur}

On Europa~200, the ratio reaches $\mathbf{2.93\times}$ at $\varepsilon = \ln 4$ (572 vs.\ 195 correct retrievals out of 6{,}000 queries), then declines. At $\varepsilon = \ln 3$ the ratio is $2.61\times$,
confirming the fingerprint persists under heavy perturbation.
Figure~\ref{fig:acc_curves} \chg{(Appendix~\ref{app:table})} shows the underlying Acc@1 curves; dividing the gray
(\mscale) curve by the purple (\mrandom) curve yields the purple ratio in
Figure~\ref{fig:ext_results}.

\noindent
Meertens~500 ($\chi_{\mathrm{mean}}=8.8\%$) peaks at $\mathbf{3.38\times}$ at $\varepsilon = \ln 7$ (3{,}314 vs.\ 981 of 15{,}000). SymbTr~200
($\chi_{\mathrm{mean}}=21.5\%$) peaks at $\mathbf{2.10\times}$ at $\varepsilon = \ln 3$ (252 vs.\ 120 of 6{,}000) and then shrinks to $0.93\times$ at $\ln 16$ (the adaptive attacker gives $1.01\times$ there). Turkish makam scales lie systematically outside $\mathcal{S}$, so forced replacement limits \mscale's advantage as $\varepsilon$ grows.

{\chgblock
\noindent
\textbf{Length normalisation and uncertainty.} With the unnormalised distance of our original submission, short candidates were favoured and the ratios were inflated by very small denominators (up to $47.7\times$ from 143 vs.\ 3 correct retrievals; Appendix~\ref{app:lengthnorm}). With normalisation, every ratio in this subsection rests on more than 100 correct retrievals per mechanism, and 95\% Katz intervals for the peak ratios (Europa $[2.50, 3.44]$, Meertens $[3.16, 3.61]$, SymbTr $[1.69, 2.60]$; optimistic, as trials reuse melodies) all exclude~1.\par}

\noindent
The advantage concentrates in near-diatonic melodies (pink lines,
Figure~\ref{fig:ext_results}). For Europa~200 melodies with $\chi(m) < 0.05$
($N=73$), the ratio reaches $\mathbf{3.60\times}$ at $\varepsilon = \ln 5$ ($3.53\times$ at $\ln 7$, $3.31\times$ at $\ln 3$). These melodies use
predominantly diatonic pitch classes, so \mscale's output $\chi(m') = 0$
closely matches their natural distribution, providing a strong matching signal
(consistent with Figure~\ref{fig:fingerprint}).
For chromatic melodies ($\chi(m) \geq 0.05$, $N=127$), the ratio narrows to $1.43\times$--$1.77\times$. Conversely, forced replacement into $\mathcal{S}$ distorts chromatic melodies almost as severely as random replacement, weakening the fingerprint.

\begin{figure*}[t]
  \centering
  \includegraphics[width=0.8\textwidth]{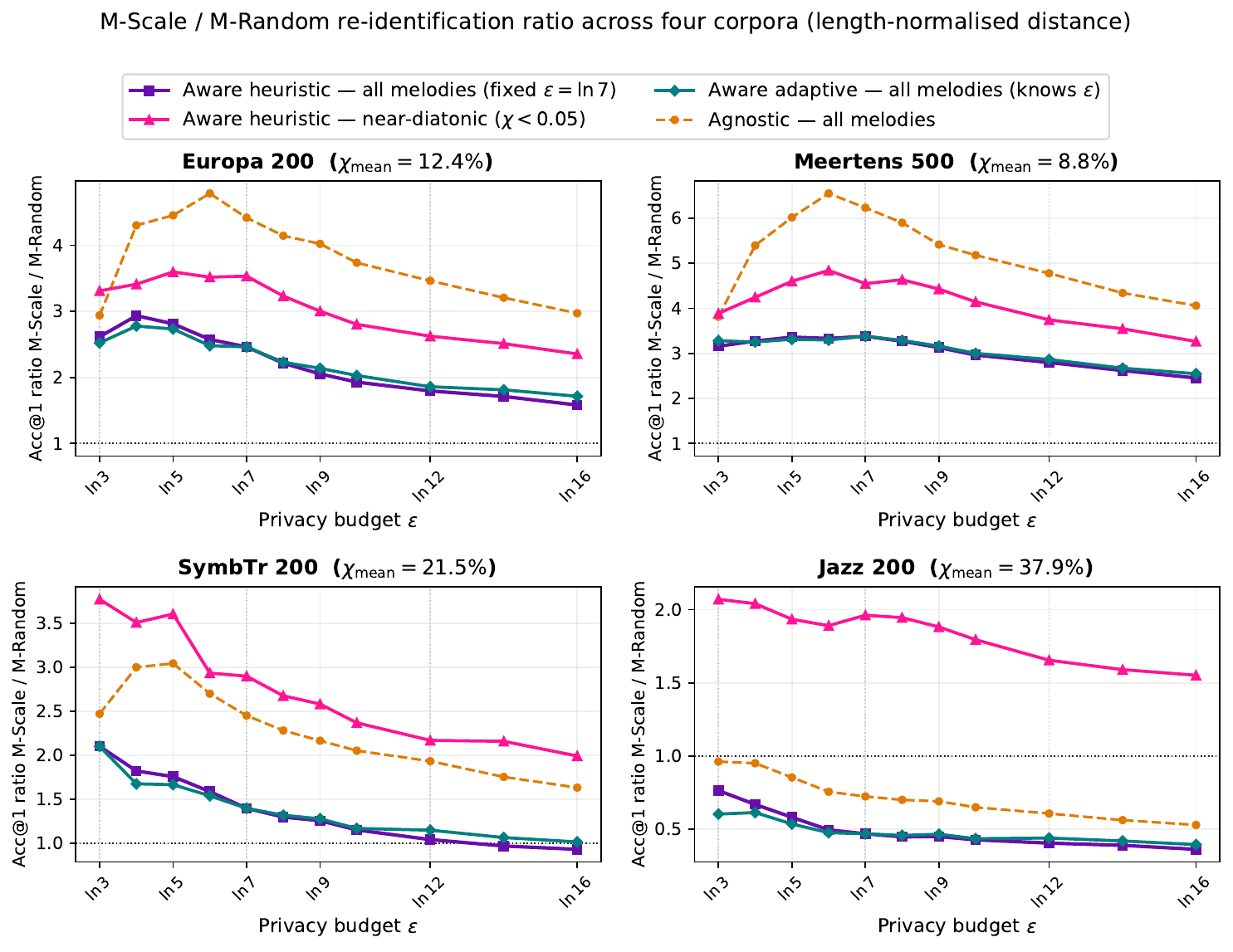}
  \caption{\mscale/\mrandom\ re-identification ratio vs.\ $\varepsilon$ for all four corpora (length-normalised distance).
           Ratios above~1: higher risk under \mscale; below~1: lower risk.
           Purple: aware heuristic (fixed $\varepsilon{=}\ln 7$).
           Teal: aware adaptive (recomputes at each $\varepsilon$).
           Pink: near-diatonic subset ($\chi(m)<0.05$).
           Orange: agnostic.
           \chg{On Jazz~200 ($\chi_{\mathrm{mean}}=37.9\%$) all whole-corpus ratios fall below~1;
only the near-diatonic subset ($N=8$) stays above~1.}
           Underlying Acc@1 curves in Figure~\ref{fig:acc_curves} \chg{(Appendix~\ref{app:table})}.}
  \label{fig:ext_results}
\end{figure*}

\subsection{Mechanism-Aware Adaptive Attacker \textit{(Figure~\ref{fig:ext_results}, teal line)}}
\label{sec:aware-adapt}

The adaptive attacker recomputes $\mathbb{E}[\chi(m')]$ at each $\varepsilon$
using the general closed-form expression (Section~\ref{sec:fingerprint}), rather
than fixing it at the $\ln 7$ heuristic. Differing only slightly in magnitude (the largest difference is $0.16$), the teal and purple ratio curves follow the same qualitative trend across all corpora: they peak at the same $\varepsilon$ on Europa~200, Meertens~500 and SymbTr~200, decline in the same direction, and reverse together on Jazz~200. The heuristic is therefore a reliable indicator of where the risk
concentrates.

\noindent
The two curves cross at $\ln 7$ by construction. Below $\ln 7$, the adaptive attacker's more accurate chromatic expectation usually raises \mrandom\ Acc@1, bringing the ratio below the heuristic: on Europa~200 at $\ln 4$, the adaptive ratio is $2.78\times$ vs.\ the heuristic's $2.93\times$. Above $\ln 7$, the correction runs in the opposite direction on every corpus, bringing the adaptive ratio above the heuristic (e.g.\ $1.71\times$ vs.\ $1.58\times$ at $\ln 16$ on Europa).

\subsection{Jazz Corpus: Reversal \textit{(Figure~\ref{fig:ext_results}, bottom-right panel)}}
\label{sec:jazz}

On the Weimar Jazz Database~v1.2~\cite{weimar2021wjazzd} ($N=200$,
$\chi_{\mathrm{mean}}=37.9\%$, only 8/200 near-diatonic), the ratio reverses
completely. The aware heuristic ratio falls from $0.76\times$ at $\ln 3$ to
$0.36\times$ at $\ln 16$; the agnostic from $0.96\times$ to $0.53\times$.
Figure~\ref{fig:acc_curves} \chg{(Appendix~\ref{app:table})} shows why: \mscale\ Acc@1 rises only from $2.1\%$ to
$11.8\%$ while \mrandom\ rises from $2.8\%$ to $32.6\%$. With 192/200 melodies
chromatic, \mscale\ maps nearly every output into the same C-major distribution,
erasing inter-melody variation. \mrandom's per-melody alphabet retains
melody-specific pitch-class structure, giving the attacker a stronger signal.
The near-diatonic subset ($N=8$) still shows ratio ${>}1$ ($2.07\times$ at
$\ln 3$, declining to $1.55\times$ at $\ln 16$).
Every Jazz melody has exactly 30 notes, so these results are unchanged by length normalisation (95\% Katz interval at $\ln 16$: $[0.33, 0.39]$). The reversal is, however, specific to the retrieval-based attackers: a likelihood-based attacker (Appendix~\ref{app:bayesian}), which uses the per-note likelihood, obtains a
ratio slightly above~1 at every reported $\varepsilon$ ($1.20\times$ at $\ln 7$,
$1.08\times$ at $\ln 16$). The direction of the gap therefore depends on the attacker as well as on the corpus.

\subsection{Discussion}
\label{sec:discussion}

\paragraph{Why Structure-Awareness Is a Liability.}
\mscale's alphabet $\mathcal{S}$ is fixed and publicly known, so any output with
$\chi(m')=0$ reveals that \mscale\ was used. The attacker can then apply the same
chromaticity penalty across all queries, exploiting the candidate database's
chromaticity distribution rather than any per-query signal. This is what drives
the reversal on Jazz (Section~\ref{sec:jazz}): when most candidates are chromatic,
a uniform penalty against high-$\chi(c)$ candidates becomes counterproductive. Because $\chi(m')=0$, the agnostic distance already applies this penalty to \mscale\ outputs, so mechanism knowledge helps only against \mrandom, and a mechanism-agnostic evaluator overstates the gap ($4.14\times$ vs.\ $2.21\times$ on Europa at $\ln 8$).

\paragraph{Why the Ratio Peaks at Intermediate $\varepsilon$.}
At low $\varepsilon$, both mechanisms perturb so aggressively that outputs cluster
near the population mean and re-identification is rare under both.
As $\varepsilon$ grows, \mscale's fingerprint becomes exploitable before
\mrandom\ can benefit from lower noise, raising the ratio. At higher $\varepsilon$,
\mrandom\ Acc@1 catches up with \mscale\ Acc@1 and the ratio falls back toward~1. The peak $\varepsilon$ shifts with corpus chromaticity: SymbTr's large
chromatic distance to $\mathcal{S}$ makes the fingerprint strong even under heavy
noise, peaking at $\ln 3$; Meertens' weaker signal requires lower noise to emerge, peaking at $\ln 7$.

\paragraph{Near-Diatonic Melodies Concentrate the Risk.}
The advantage concentrates in near-diatonic inputs, whose $\chi(m')=0$ outputs
closely resemble the originals and give the attacker a precise matching signal.
This holds on every corpus: the near-diatonic ratio exceeds the corpus-level ratio at every $\varepsilon$, including on SymbTr ($N=34$, up to ${\approx}3.8\times$) and Jazz ($N=8$).

\paragraph{Why Jazz Reverses.}
The contrast between SymbTr ($\chi_{\mathrm{mean}}=21.5\%$) and Jazz ($37.9\%$)
suggests a chromaticity threshold beyond which \mscale\ erases rather than
preserves discriminative inter-melody variation: once nearly every melody is
chromatic, mapping them all into the same C-major distribution strips the
inter-melody signal that retrieval depends on, and \mrandom's per-melody alphabet
becomes the more identifiable of the two. This holds for the retrieval-based attackers only; the likelihood-based attacker is not misled in this way (Section~\ref{sec:jazz}).

\paragraph{Heuristic vs.\ Adaptive: Crossing at $\ln 7$.}
The fixed heuristic mispredicts \mrandom\ output chromaticity away from $\ln 7$: below it, heavy noise pushes the outputs of most melodies more chromatic than predicted, and above it less. The heuristic thus usually slightly overstates the ratio below $\ln 7$ and understates it above (Section~\ref{sec:aware-adapt}; Meertens $\ln 16$: $2.45\times$ vs.\ $2.55\times$).

\paragraph{Attacker Hierarchy and Corpus Skew.}
On a synthetic key-balanced dataset, the aware-heuristic ratio at $\ln 7$ falls from $2.46\times$ to $1.36\times$ (Appendix~\ref{app:ablation}): most of the gap comes from corpus key skew. On the fixed-length corpora, the likelihood-based attacker (Appendix~\ref{app:bayesian}) obtains larger ratios (e.g.\ $7.98\times$ vs.\ $0.93\times$ on SymbTr at $\ln 16$), so the heuristic can substantially underestimate the gap.

\section{Conclusion}
\label{sec:conclusion}
Equal $\varepsilon$ does not imply equal re-identification risk. By forcing
$\chi(m')=0$ on every output, \mscale's fixed alphabet $\mathcal{S}$ creates a
structural fingerprint that a mechanism-aware attacker exploits to re-identify melodies up to $3.4\times$ more often than under \mrandom, with a gap whose size depends on the corpus. Yet, \chg{under retrieval-based
attackers,} the same fingerprint reverses direction on highly chromatic corpora
such as Weimar Jazz,
where collapsing nearly every melody into a single diatonic distribution erases
the very variation retrieval depends on. Structure-awareness is therefore a
double-edged sword whose sign \chg{depends on the structural relationship between
the corpus and the replacement alphabet, and on the strength of the attacker}: a factor that carries no signature in
$\varepsilon$ and that practitioners must audit independently of the privacy
budget.

\noindent\textbf{Future work.}
A key-adaptive mechanism that selects $\mathcal{A}$ from the inferred input key
would suppress the fingerprint without sacrificing utility, and given a corpus
chromaticity distribution the risk-minimising $\mathcal{A}$ under $\varepsilon$-LDP
may admit a closed-form characterisation. Extensions to polyphony and longer
sequences would test whether the chromatic fingerprint remains the dominant
leakage channel once additional structural signals are available.

\bibliographystyle{plainnat}
\bibliography{main}

\appendix
\section{Appendix}
\label{sec:appendix}

\subsection{Notation and Pitch-Class Representation}
\label{app:pitchclass}

MIDI integers $\in\{0,\ldots,127\}$. Pitch class: $n \bmod 12$. Octave: $\lfloor n/12 \rfloor$.
The C-major scale $\mathcal{S} = \{0,2,4,5,7,9,11\}$ contains 7 of the 12 pitch classes.
The remaining 5 are chromatic; their proportion in a melody is $\chi(m)$.

\begin{table}[H]
\centering\footnotesize
\caption{Pitch classes, note names, and C-major membership.}
\label{tab:pitchclasses}
\begin{tabular}{cccc}
\toprule
PC & Note & C-major & Keyboard \\
\midrule
0  & C   & \checkmark & white \\
1  & C\# &     & black \\
2  & D   & \checkmark & white \\
3  & D\# &     & black \\
4  & E   & \checkmark & white \\
5  & F   & \checkmark & white \\
6  & F\# &     & black \\
7  & G   & \checkmark & white \\
8  & G\# &     & black \\
9  & A   & \checkmark & white \\
10 & A\# &     & black \\
11 & B   & \checkmark & white \\
\bottomrule
\end{tabular}
\end{table}

\subsection{Randomised Response and LDP Proof}
\label{app:pderivation}
\label{app:ldpproof}

\noindent\textbf{Derivation of $p$.}
For input $x \in \mathcal{A}$ (alphabet size $k$), the worst-case LDP ratio at output $y=x$ is:
\[
\frac{\Pr[\mathcal{M}(x)=x]}{\Pr[\mathcal{M}(x')=x]} = \frac{p}{(1-p)/(k-1)}.
\]
Setting equal to $e^\varepsilon$ and solving: $p = e^\varepsilon/(e^\varepsilon + k - 1)$.
At $k=7$: $p(\ln 3)=1/3$, $p(\ln 7)=7/13$, $p(\ln 12)=2/3$.

\begin{claim}
Both \mrandom\ and \mscale\ satisfy $\varepsilon$-LDP with $k=7$.
\chg{The guarantee is per note and over pitch classes. The octave $\lfloor m_i/12\rfloor$
and the melody length are released unperturbed and are not covered by it; over full
MIDI pitches the mechanisms are not $\varepsilon$-LDP. By basic composition, a melody
of $n$ notes satisfies $n\varepsilon$-LDP over its pitch-class sequence.}
\end{claim}

\begin{proof}
Fix $x, x' \in \{0,\ldots,11\}$ and any output $y$. Let $\mathcal{A}$ be the
replacement alphabet ($\mathcal{A}=\mathcal{S}$ for \mscale; fixed per melody for \mrandom).

\textbf{Case 1: $x \in \mathcal{A}$.}
$\Pr[\mathcal{M}(x)=y] = p$ if $y=x$; $(1-p)/(k-1)$ if $y\in\mathcal{A}\setminus\{x\}$; $0$ otherwise.

\textbf{Case 2: $x \notin \mathcal{A}$.}
$\Pr[\mathcal{M}(x)=y] = 1/k$ if $y\in\mathcal{A}$; $0$ otherwise.

\begin{table}[H]
\centering\footnotesize
\caption{All cases for $\varepsilon$-LDP verification.}
\label{tab:ldp_cases}
\begin{tabular}{lllc}
\toprule
$x$ & $x'$ & Max ratio & At $\varepsilon=\ln 7$ \\
\midrule
$\in \mathcal{A}$ & $\in \mathcal{A}$ & $p(k-1)/(1-p) = e^\varepsilon$ & $7.00$ \\
$\in \mathcal{A}$ & $\notin \mathcal{A}$ & $pk < e^\varepsilon$ & $3.77$ \\
$\notin \mathcal{A}$ & $\in \mathcal{A}$ & $(e^\varepsilon+k-1)/k < e^\varepsilon$ & $1.86$ \\
$\notin \mathcal{A}$ & $\notin \mathcal{A}$ & $1$ & $1.00$ \\
\bottomrule
\end{tabular}
\end{table}

Substituting $p = e^\varepsilon/(e^\varepsilon+k-1)$ verifies each case.
For \mrandom, $\mathcal{A}$ is random but fixed per melody; the argument holds for every
realisation, hence unconditionally.
\end{proof}

\subsection{Mechanism Pseudocode}
\label{app:algorithms}

\subsubsection{{\upshape\mrandom} and {\upshape\mscale}}
\label{app:alg:mrandom}
\label{app:alg:mscale}

\begin{algorithmic}[1]
\Require $\mathbf{m}=(m_1,\ldots,m_n)$, $\varepsilon$
\State $p \gets e^\varepsilon/(e^\varepsilon+6)$
\State $\mathcal{A} \gets \textsc{Sample}(\{0,\ldots,11\},7)$ \Comment{\mrandom: random; \mscale: fixed $\mathcal{S}$}
\For{$i=1$ \textbf{to} $n$}
  \State $\mathit{pc} \gets m_i \bmod 12$;\; $\mathit{oct} \gets \lfloor m_i/12\rfloor$
  \If{$\mathit{pc} \in \mathcal{A}$}
    \State $m'_i \gets m_i$ w.p.\ $p$; else $\mathit{oct}\times12 + \textsc{Uniform}(\mathcal{A}\setminus\{\mathit{pc}\})$
  \Else\; $m'_i \gets \mathit{oct}\times12 + \textsc{Uniform}(\mathcal{A})$
  \EndIf
\EndFor
\State \Return $\mathbf{m}'$
\end{algorithmic}

The only difference between mechanisms is line~2.

\subsubsection{Attack Protocols}
\label{app:alg:attacks}

Here $n_i=\min(|m'|,|c_i|)$; ties are broken by the lowest index.

\textbf{Agnostic attacker.}
\begin{algorithmic}[1]
\Require $m'$, database $\{c_i\}$, weight $\alpha$
\For{$i=1$ \textbf{to} $N$}
  \State $s_i \gets d_{\mathrm{IH}}(m',c_i)/(n_i{-}1) + \alpha\,|\chi(m')-\chi(c_i)|$
\EndFor
\State \Return $\arg\min_i s_i$
\end{algorithmic}

\textbf{Mechanism-aware heuristic attacker, \mscale\ output.}
\begin{algorithmic}[1]
\Require $m'$, database $\{c_i\}$, weight $\alpha$
\For{$i=1$ \textbf{to} $N$}
  \State $s_i \gets d_{\mathrm{IH}}(m',c_i)/(n_i{-}1) + \alpha\,\chi(c_i)$
\EndFor
\State \Return $\arg\min_i s_i$
\end{algorithmic}

\textbf{Mechanism-aware heuristic attacker, \mrandom\ output.}
\begin{algorithmic}[1]
\Require $m'$, database $\{c_i\}$, weight $\alpha$
\For{$i=1$ \textbf{to} $N$}
  \State $\hat{f}_i \gets 535/1716 + (36/143)\,\chi(c_i)$
  \State $s_i \gets d_{\mathrm{IH}}(m',c_i)/(n_i{-}1) + \alpha\,|\chi(m')-\hat{f}_i|$
\EndFor
\State \Return $\arg\min_i s_i$
\end{algorithmic}

\subsection{Derivation of Expected Chromatic Fraction}
\label{app:fingerprint}
\label{app:prop1proof}

\noindent\textbf{\mscale.}
Every output note is drawn from $\mathcal{S}$, so $\mathbb{E}[\chi(m')] = 0$.

\noindent\textbf{\mrandom\ (Proof of Proposition~\ref{prop:mrand_chi}).}
At $\varepsilon = \ln 7$ ($p=7/13$). By linearity of expectation, compute $\Pr(\text{output chromatic})$
for each note, conditioning on input type. Let $f = \chi(m)$.

\noindent\textit{Case 1: Chromatic input} (prob.\ $f$). Fix chromatic $c$; 4 of 11 remaining PCs are chromatic.
\begin{itemize}
  \item $c \in \mathcal{A}$ (prob.\ $7/12$): retain (chromatic, prob.\ $7/13$); or replace from $\mathcal{A}\setminus\{c\}$ (chromatic prob.\ $4/11$, weight $6/13$).
  \item $c \notin \mathcal{A}$ (prob.\ $5/12$): replace from $\mathcal{A}$ (chromatic prob.\ $4/11$).
\end{itemize}
\[
P_{cc} = \tfrac{7}{12}\!\left[\tfrac{7}{13}+\tfrac{6}{13}\cdot\tfrac{4}{11}\right]+\tfrac{5}{12}\cdot\tfrac{4}{11} = \tfrac{967}{1716}.
\]

\noindent\textit{Case 2: Diatonic input} (prob.\ $1-f$). Fix diatonic $d$; 5 of 11 remaining PCs are chromatic.
\begin{itemize}
  \item $d \in \mathcal{A}$ (prob.\ $7/12$): retain (diatonic); or replace (chromatic prob.\ $5/11$, weight $6/13$).
  \item $d \notin \mathcal{A}$ (prob.\ $5/12$): replace (chromatic prob.\ $5/11$).
\end{itemize}
\[
P_{dc} = \tfrac{7}{12}\cdot\tfrac{6}{13}\cdot\tfrac{5}{11}+\tfrac{5}{12}\cdot\tfrac{5}{11} = \tfrac{535}{1716}.
\]

\noindent\textit{Combining:}
\[
\mathbb{E}[\chi(m')] = P_{dc} + (P_{cc}-P_{dc})f = \tfrac{535}{1716}+\tfrac{36}{143}f.
\]
\noindent This completes the proof. \hfill$\square$

\noindent Monte Carlo verification ($8{,}000$ trials at each of 13 values of $f\in[0,1]$) agrees with the formula to within $0.0031$ at every point, consistent with sampling error.

\subsection{Variance Matching for Distance Weight $\alpha$}
\label{app:alpha}

Require equal marginal variance from both distance terms over all pairs $(a,b)$:
\[
\alpha = \sqrt{\frac{\mathrm{Var}(d_{\mathrm{IH}})}{\mathrm{Var}((n-1)|\chi(a)-\chi(b)|)}}.
\]
Computed on all $\binom{200}{2}=19{,}900$ Europa pairs:
$\mathrm{Var}(d_{\mathrm{IH}})=16.86$, $\mathrm{Var}((n-1)|\chi(a)-\chi(b)|)=6.15$,
giving $\alpha=\sqrt{16.86/6.15}\approx 1.66$.
The length-normalised distance divides both terms by $n-1$, so their relative weight is unchanged and we keep $\alpha=1.66$. Sensitivity analysis ($\alpha\in\{1.2, 1.9\}$ at $\varepsilon\in\{\ln 3,\ln 7,\ln 16\}$) changes the aware-heuristic ratio by at most $0.13$ and never changes its direction on Europa, Meertens or Jazz; on SymbTr at $\ln 16$ it ranges from $0.91\times$ to $1.01\times$.

\subsection{Full Experimental Results}
\label{app:table}

Table~\ref{tab:main} reports Acc@1 with 95\% Wilson score confidence intervals
for all three attacker types across six $\varepsilon$ values on Europa~200.
\mscale\ Acc@1 is identical across all three attacker types because
$\chi(m')=0$ for every \mscale\ output, making the ranking independent of
attacker knowledge level. The ratio therefore reflects solely how each
attacker models the \mrandom\ denominator.

\begin{figure*}[t]
  \centering
  \includegraphics[width=0.8\textwidth]{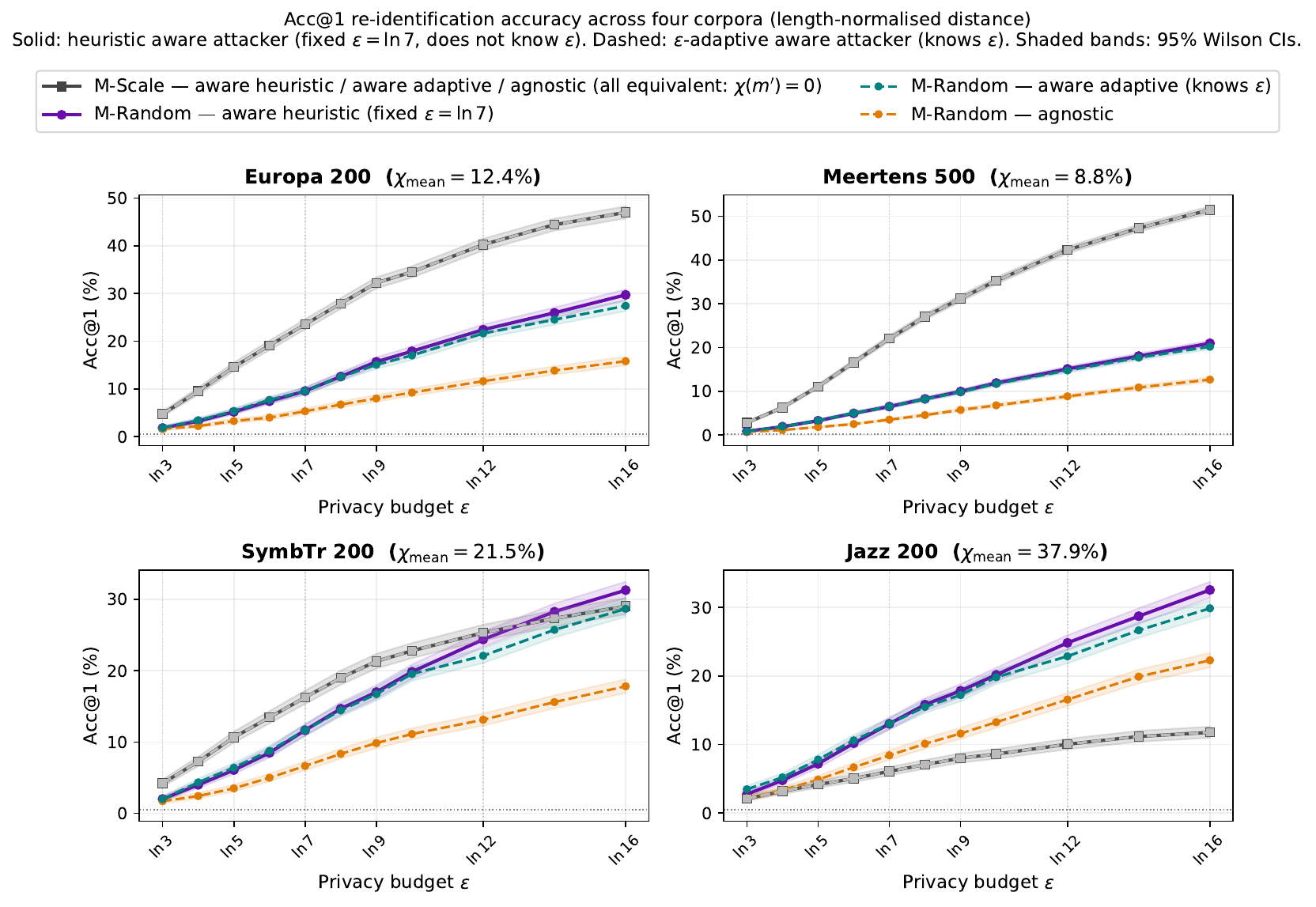} \caption{Acc@1 (\%) vs.\ $\varepsilon$ for all four corpora (length-normalised distance).
           Dividing the gray curve by each coloured curve gives the corresponding ratio in Figure~\ref{fig:ext_results}.
           \textbf{Dark gray} (squares): \mscale\ (numerator; identical under all three attacker types since $\chi(m')=0$ always).
           \textbf{Purple}: \mrandom, aware heuristic (fixed $\varepsilon{=}\ln 7$).
           \textbf{Teal} (dashed): \mrandom, aware adaptive (recomputes $\mathbb{E}[\chi(m')]$ at each $\varepsilon$).
           \textbf{Orange} (dashed): \mrandom, agnostic.
           Shaded bands: 95\% Wilson CIs.}
  \label{fig:acc_curves}
\end{figure*}

\begin{table*}[t]
\centering
\footnotesize
\caption{Acc@1 (\%) with 95\% Wilson score CIs on Europa~200 ($N=200$, 30 trials, length-normalised distance).
         \mscale\ Acc@1 is identical under all three attacker types (see text).
         \textbf{Bold}: largest ratio in the table per attacker type.
         Baseline: random guessing $= 0.5\%$; non-private $= 100\%$.
         Heuristic and adaptive coincide at $\ln 7$ by construction.}
\label{tab:main}
\begin{tabular}{l c r@{\;}l r@{\;}l r}
\toprule
Attacker & $\varepsilon$ &
  \multicolumn{2}{c}{\mscale\ Acc@1 (\%)} &
  \multicolumn{2}{c}{\mrandom\ Acc@1 (\%)} &
  Ratio \\
\midrule
\multirow{6}{*}{Agnostic}
  & $\ln 3$ &4.75 & [4.24, 5.32] & 1.62 & [1.33, 1.97] & $2.94\times$ \\
  & $\ln 5$ &14.62 & [13.75, 15.53] & 3.28 & [2.86, 3.76] & $\mathbf{4.45\times}$ \\
  & $\ln 7$ &23.55 & [22.49, 24.64] & 5.33 & [4.79, 5.93] & $4.42\times$ \\
  & $\ln 8$ &27.90 & [26.78, 29.05] & 6.73 & [6.13, 7.40] & $4.14\times$ \\
  & $\ln 12$ &40.27 & [39.03, 41.51] & 11.63 & [10.85, 12.47] & $3.46\times$ \\
  & $\ln 16$ &47.03 & [45.77, 48.30] & 15.83 & [14.93, 16.78] & $2.97\times$ \\
\midrule
\multirow{6}{*}{Aware heuristic}
  & $\ln 3$ &4.75 & [4.24, 5.32] & 1.82 & [1.51, 2.19] & $2.61\times$ \\
  & $\ln 5$ &14.62 & [13.75, 15.53] & 5.20 & [4.67, 5.79] & $\mathbf{2.81\times}$ \\
  & $\ln 7$ &23.55 & [22.49, 24.64] & 9.57 & [8.85, 10.34] & $2.46\times$ \\
  & $\ln 8$ &27.90 & [26.78, 29.05] & 12.60 & [11.78, 13.46] & $2.21\times$ \\
  & $\ln 12$ &40.27 & [39.03, 41.51] & 22.43 & [21.40, 23.51] & $1.79\times$ \\
  & $\ln 16$ &47.03 & [45.77, 48.30] & 29.73 & [28.59, 30.90] & $1.58\times$ \\
\midrule
\multirow{6}{*}{Aware adaptive}
  & $\ln 3$ &4.75 & [4.24, 5.32] & 1.88 & [1.57, 2.26] & $2.52\times$ \\
  & $\ln 5$ &14.62 & [13.75, 15.53] & 5.35 & [4.81, 5.95] & $\mathbf{2.73\times}$ \\
  & $\ln 7$ &23.55 & [22.49, 24.64] & 9.57 & [8.85, 10.34] & $2.46\times$ \\
  & $\ln 8$ &27.90 & [26.78, 29.05] & 12.52 & [11.70, 13.38] & $2.23\times$ \\
  & $\ln 12$ &40.27 & [39.03, 41.51] & 21.67 & [20.64, 22.73] & $1.86\times$ \\
  & $\ln 16$ &47.03 & [45.77, 48.30] & 27.43 & [26.32, 28.58] & $1.71\times$ \\
\bottomrule
\end{tabular}
\end{table*}

\subsection{Effect of Length Normalisation}
\label{app:lengthnorm}

Our original submission used the unnormalised distance
$d_{\mathrm{IH}}(a,b)+\alpha(n-1)|\chi(a)-\chi(b)|$. Because $d_{\mathrm{IH}}$ counts
mismatches over the shorter melody, short candidates receive systematically smaller
distances, and on corpora of variable length the attack degenerates: \mrandom\ queries are
matched to a few short melodies and \mrandom\ Acc@1 can fall below chance.
Table~\ref{tab:lengthnorm} compares the two distances at the headline $\varepsilon$ of
the original submission (the peak ratio, or the minimum for Jazz). The unnormalised
ratios are inflated by very small denominators; with normalisation, predictions spread
over almost the whole database and every normalised ratio in the table rests on hundreds
of correct retrievals. Jazz, where every melody has 30 notes, is unaffected.

\begin{table*}[t]
\centering
\footnotesize
\caption{Aware-heuristic results with the unnormalised (U) and length-normalised (N)
         distance. Counts are correct retrievals out of $30N$ queries. Distinct: number of
         candidates ever returned for \mrandom\ queries at $\ln 8$; Top share: share of
         \mrandom\ predictions taken by the most frequent candidate at $\ln 8$.}
\label{tab:lengthnorm}
\begin{tabular}{lccccc}
\toprule
Corpus & $\varepsilon$ & Ratio (U) & Ratio (N) & Distinct (U $\to$ N) & Top share (U $\to$ N) \\
\midrule
Europa & $\ln 8$ & $14.38\times$ (115 vs.\ 8) & $2.21\times$ (1{,}674 vs.\ 756) & 68 $\to$ 199 of 200 & 87.9\% $\to$ 6.7\% \\
Meertens & $\ln 16$ & $21.29\times$ (1{,}341 vs.\ 63) & $2.45\times$ (7{,}725 vs.\ 3{,}150) & 169 $\to$ 493 of 500 & 45.4\% $\to$ 4.3\% \\
SymbTr & $\ln 5$ & $47.67\times$ (143 vs.\ 3) & $1.76\times$ (639 vs.\ 364) & 63 $\to$ 198 of 200 & 73.7\% $\to$ 3.4\% \\
Jazz & $\ln 16$ & $0.36\times$ (707 vs.\ 1{,}954) & $0.36\times$ (707 vs.\ 1{,}954) & 200 $\to$ 200 of 200 & 5.3\% $\to$ 5.3\% \\
\bottomrule
\end{tabular}
\end{table*}

\subsection{Balanced Dataset Ablation}
\label{app:ablation}

{\chgblock
A synthetic dataset of 200 diatonic melodies whose keys are spread evenly over all
12 pitch classes (16--17 per key) eliminates natural key-distribution skew. Under the
mechanism-aware heuristic attacker, the \mscale/\mrandom\ ratio at
$\varepsilon \in \{\ln 3, \ln 7, \ln 12\}$ is $1.73\times$, $1.36\times$ and $1.04\times$, compared with $2.61\times$, $2.46\times$ and $1.79\times$ on Europa at the same $\varepsilon$ (Table~\ref{tab:main}). Removing key skew therefore shrinks the aware gap towards~1: most of the Europa gap comes from corpus key-distribution skew. Under the agnostic attacker the ratios also shrink ($2.03\times$, $1.66\times$, $1.24\times$ vs.\ $2.94\times$, $4.42\times$, $3.46\times$ on Europa).\par}

\subsection{Likelihood-Based Attacker}
\label{app:bayesian}

This attacker ranks candidates by descending log-likelihood
$\sum_{i\le n} \log P(m'_i \mid c_i)$ over the first $n=\min(|m'|,|c|)$ notes, where
$P(m'_i \mid c_i)$ is the per-note randomised-response probability over pitch classes.
For \mscale\ this is analytic; for \mrandom\ the attacker marginalises over all
$\binom{12}{7}=792$ possible alphabets.
It is not an optimal attacker: it ignores the released octave and melody length, and
because the sum runs over the shorter melody, short candidates accumulate fewer negative
terms and are favoured, the same length bias as the unnormalised distance. Its results
are therefore interpretable only on corpora of (nearly) fixed length: Jazz (all melodies
30 notes) and SymbTr (197/200 melodies 30 notes).

\noindent\textbf{Jazz~200.}
The ratio is ${>}1$ at every reported $\varepsilon$ ($1.14\times$ at $\ln 3$,
$1.20\times$ at $\ln 7$, $1.08\times$ at $\ln 16$), and \mscale\ Acc@1 reaches $98.2\%$ at
$\ln 16$, compared with $11.8\%$ for the heuristic. The reversal seen by the
distance-based attackers therefore does not hold against this attacker.

\noindent\textbf{SymbTr~200.}
The ratio is ${>}1$ at every reported $\varepsilon$ ($2.38$--$23.83\times$), whereas the
heuristic ratio falls below~1 at high $\varepsilon$; \mscale\ Acc@1 reaches $82.1\%$
at $\ln 16$.

\noindent\textbf{Europa~200 and Meertens~500.}
On these variable-length corpora the attacker is weaker than the distance-based ones
(e.g.\ \mscale\ Acc@1 $35.2\%$ vs.\ $47.0\%$ for the heuristic on Europa at $\ln 16$),
and we do not interpret its ratios.

\subsection{Limitations}
\label{app:limitations}

\noindent\textbf{Fixed C-major replacement set.}
\mscale\ uses C-major as its fixed alphabet. The fingerprint strength depends on the
mismatch between the corpus and this specific set; corpora in other keys or modes
would exhibit different magnitudes (as demonstrated by SymbTr and Jazz results).

\noindent\textbf{Heuristic distance approximation.}
The mechanism-aware heuristic attacker for \mrandom\ uses the
Proposition~\ref{prop:mrand_chi} formula as a fixed approximation across all
$\varepsilon$ values. Neither it nor the $\varepsilon$-adaptive version is an optimal attacker, and the likelihood-based attacker (Appendix~\ref{app:bayesian}) shows that a different attacker can reverse the direction of the gap, so our ratios are not bounds on the true gap.

{\chgblock
\noindent\textbf{Unperturbed octave and length.}
Both are released in the clear and carry substantial identifying information on
their own. They are common to both mechanisms, so they do not affect the comparison,
but absolute Acc@1 values understate the risk of a full release. Canonicalising the
octave would remove this channel.

\noindent\textbf{Uncertainty.} Our intervals treat the $30N$ queries as independent, although the 30 trials reuse the same melodies; intervals that resample melodies would be wider.\par}

\noindent\textbf{Closed-world assumption.}
The attacker has access to the exact database of original melodies. In open-world
settings where the original may not be in the database, Acc@1 would be lower and
the mechanism comparison may differ.

\noindent\textbf{Melody length and monophony.}
All experiments use monophonic melodies of \chg{at most 30 notes. Because length
handling differs across corpora (filtering vs.\ truncation), cross-corpus comparisons
are partly confounded by melody length.} Re-identification accuracy
and the relative advantage of \mscale\ over \mrandom\ may differ for longer sequences
or polyphonic music, where additional structural signals become available.

\end{document}